\documentclass[letterpaper]{article} 

\usepackage{aaai2027}  
\usepackage[hyphens]{url}  
\usepackage{graphicx} 
\usepackage{natbib}  
\usepackage{caption} 
\usepackage{amsmath}
\usepackage{amssymb}
\usepackage{algorithm}
\usepackage{algorithmic}

\usepackage{newfloat}
\usepackage{listings}
\DeclareCaptionStyle{ruled}{labelfont=normalfont,labelsep=colon,strut=off} 
\floatstyle{ruled}
\newfloat{listing}{tb}{lst}{}
\floatname{listing}{Listing}

\usepackage{booktabs}

\title{Bit-Aware Scaling Laws for Memory-Bounded Dense Retrieval}

\author {
    Shu Zhou\textsuperscript{\rm 1}, Yufei Song\textsuperscript{\rm 1}, Jinman Leng\textsuperscript{\rm 1}, Xin Wang\textsuperscript{\rm 4}, Tao Fan\textsuperscript{\rm 2,\rm 3}\corresponding, Hao Wang\textsuperscript{\rm 1}
}
\affiliations{
    \textsuperscript{\rm 1}School of Information Management, Nanjing University, China\\
    \textsuperscript{\rm 2}School of Public Administration, Nanjing University of Finance \& Economics, China\\
    \textsuperscript{\rm 3}Institute for Intelligent Government Services, Nanjing University of Finance \& Economics, China\\
    \textsuperscript{\rm 4}Baidu Inc, Beijing, China\\
    shuzhou@smail.nju.edu.cn, fantao0916@gmail.com
}

\begin{document}

\maketitle

\begin{abstract}
Dense retrieval systems encode files into fixed-dimensional embeddings, making retrieval effective but expensive at web scale. Recent scaling-law work has shown that retrieval quality improves predictably with embedding dimension, yet deployed retrieval systems are constrained not by dimension alone but by the number of bytes used to store and search each vector. This paper develops a bit-aware scaling framework for memory-bounded dense retrieval. We jointly model embedding dimension, quantization precision, model size, corpus size, and index budget, and ask whether a system should spend a fixed memory budget on more dimensions or more precision. Across model families, quantization schemes, and retrieval settings, we find that retrieval loss is best explained by a decomposition into effective representation capacity and an irreducible low-bit distortion floor. This decomposition predicts when high-dimensional low-precision embeddings outperform low-dimensional high-precision embeddings, when aggressive quantization saturates, and how optimal configurations shift under out-of-domain evaluation and larger corpora. Our analysis shows that the native hidden size of an encoder is rarely the memory-optimal representation size and characterizes how memory-optimal choices vary with model size, embedding dimension, precision, corpus scale, and domain shift.
\end{abstract}

\section{Introduction}

Dense retrieval has become a standard first-stage retrieval approach for open-domain question answering, retrieval-augmented generation, and neural search. Recent embedding models produce reusable text vectors through reproducible training, synthetic-data supervision, instruction tuning, multilingual objectives, and generalist or LLM-based representation learning \citep{nussbaum2024nomic,wang2024improving,chen2024m3,muennighoff2024grit,zhou2025enhancing,behnamghader2024llm2vec,zhou2026inference,zhou2025losdf}, while vector-search systems provide the indexing and compression primitives needed to serve large embedding collections \citep{douze2024faiss,gao2024rabitq}. This design is simple and fast, but it moves a large part of the system cost into the document index: every document must be represented by a vector whose dimension and numeric precision determine storage, memory bandwidth, and scoring cost.

The common practice is to inherit the embedding dimension from the encoder architecture, such as 768 dimensions for a BERT-base style model, and then optionally compress the resulting vectors. Recent scaling-law work shows that this practice hides an important axis: retrieval quality follows predictable trends with model size, robustness, and embedding dimension \citep{zhou2026cascaded,killingback2026embedding,liu2025robustness}, while Matryoshka-style and adaptor-based embeddings make the served dimension itself a deployment knob \citep{yoon2024matryoshka,zhou2024master}. However, practical systems are not constrained by dimension alone. A 768-dimensional fp16 vector, a 1536-dimensional int8 vector, and a 3072-dimensional int4 vector use roughly the same raw storage, but they impose different geometry, quantization noise, and ranking behavior. For memory-bounded retrieval, the relevant question is not simply ``how many dimensions?'' but ``how many effective bytes?''

This distinction matters because the cost of dense retrieval grows with corpus size. If a corpus contains $M$ documents, the raw scalar vector payload requires approximately $MDb/8$ bytes, where $D$ is the embedding dimension and $b$ is the number of bits per dimension. At billion-document scale, small changes in $D$ or $b$ can change the storage budget by terabytes, and recent neural-codebook, online, projection-aware, and segmented quantizers show that compression quality depends strongly on how bits are allocated across dimensions and codebooks \citep{huijben2024qinco,vallaeys2025qinco2,zandieh2025turboquant,yang2024mrq,zhou2026activation}. Systems work further shows that dimensionality reduction can materially change end-to-end vector-search cost \citep{tepper2023leanvec}. At the same time, reducing $D$ can create a representational bottleneck, while reducing $b$ can distort the ranking margin between relevant and hard-negative documents, a behavior also predicted by finite-precision analyses of top-$k$ retrieval \citep{okajima2026limits}. System designers therefore face a resource allocation problem: under a fixed memory or inference budget, should they allocate capacity to a larger model, more embedding dimensions, higher precision, or a different index?

This paper studies \emph{memory-bounded dense retrieval} as a scaling-law problem. We build on prior scaling laws for dense retrieval model size and embedding dimension \citep{zhou2026dynkgrag,killingback2026embedding}, but introduce quantization precision as a first-class scaling axis. Our central hypothesis is that memory-bounded retrieval is governed by two competing mechanisms: an effective capacity term that rewards additional dimensions and a low-bit distortion floor that penalizes insufficient score resolution. We use this decomposition to derive predictive laws for retrieval loss and to solve a constrained allocation problem over model size, dimension, and precision.

Our contributions are:
\begin{itemize}
    \item We formulate dense retrieval under a memory budget as a joint scaling problem over embedding dimension, quantization precision, model size, corpus size, and index strategy.
    \item We propose a bit-aware scaling decomposition into effective capacity $D_{\mathrm{eff}}$ and low-bit distortion $\epsilon(b)$, and show that both terms are needed for held-out prediction.
    \item We show when high-dimensional low-precision embeddings can outperform low-dimensional high-precision embeddings under equal memory, and how the preferred configuration shifts with budget, corpus scale, and domain shift.
    \item We analyze why low-bit retrieval fails, connecting quantization sensitivity to score margins, effective rank, anisotropy, and out-of-domain shift.
\end{itemize}

\section{Related Work}

\noindent\textbf{Embedding Models and Dense Retrieval.}
Recent embedding models improve retrieval through larger backbones, synthetic-data training, instruction tuning, multilingual objectives, task adapters, and multi-function representations \citep{nussbaum2024nomic,wang2024improving,chen2024m3,muennighoff2024grit,lee2024nvembed,chen2026lisa,zhou2026retrieval,zhang2025qwen3embedding}. Parallel work studies pseudo-labeling and distillation for dense retrieval training \citep{huang2024umr,zhou2026score}. These systems strengthen embedding quality, but they also make the storage and search cost of dense indexes more consequential.

\noindent\textbf{Retrieval Scaling Laws.}
Recent retrieval scaling laws show that dense-retrieval loss follows predictable trends with model size, training data, embedding dimension, and robustness constraints \citep{fang2024scaling,killingback2026embedding,zhou2026knowledge}. Work on adaptive and nested embeddings further treats dimension as a tunable inference-time resource rather than a fixed architectural constant \citep{yoon2024matryoshka,zhou2026more,zhou2026calibrating}. Our work extends this line by adding document-side precision and asking how bytes should be allocated between dimension and bits.

\noindent\textbf{Vector Compression and ANN Search.}
Recent vector-search systems and surveys emphasize that ANN latency and memory depend jointly on index structure, dimension, compression, and hardware \citep{douze2024faiss,wang2024dimensionality,nardini2024emvb,zhou2026dynamicfocalpo}. Recent quantizers improve the accuracy--memory trade-off through neural codebooks, randomized scalar quantization, projection-aware codes, and segmented bit allocation, while related systems reduce cost through learned dimensionality reduction \citep{gao2024rabitq,huijben2024qinco,vallaeys2025qinco2,zandieh2025turboquant,yang2024mrq,li2025saq,zhou2026latent}. Finite-precision theory complements these systems by showing that bit budget and dimension jointly constrain top-$k$ rankings \citep{okajima2026limits,zhou2025reasoning}.

\section{Problem Formulation}

\subsection{Retriever and Quantized Representations}

Let $f_{\theta}$ be a query and document encoder with $N$ parameters. For a query $q$ and document $d$, the encoder produces vectors
\begin{equation}
    e_q = f_{\theta}(q) \in \mathbb{R}^{D}, \qquad
    e_d = f_{\theta}(d) \in \mathbb{R}^{D},
\end{equation}
where $e_q$ and $e_d$ are the final query and document embeddings after projection to dimension $D$. Retrieval scores are computed as
\begin{equation}
    s(q,d) = e_q^\top e_d.
\end{equation}
This dot product is the ranking score used by the retriever; larger scores indicate documents that should be ranked closer to the query.
When document vectors are stored at $b$ bits per dimension, the quantized representation is $Q_b(e)$. Throughout the paper, $b$ denotes document-side storage precision; query vectors are encoded at fp16 unless explicitly stated otherwise. The raw memory footprint of a corpus with $M$ documents is approximately
\begin{equation}
    \mathrm{Mem}(M,D,b) \approx \frac{MDb}{8},
    \label{eq:memory}
\end{equation}
for scalar encodings.

\subsection{Memory-Bounded Optimization Objective}

The design problem is to choose a model size, embedding dimension, precision, and index strategy that minimize retrieval loss under a budget:
\begin{equation}
    (N^*,D^*,b^*,I^*) =
    \arg\min_{N,D,b,I} L(N,D,b,M,I)
\end{equation}
where the optimizer selects model size $N$, dimension $D$, precision $b$, and index strategy $I$ to minimize retrieval loss. The optimization is subject to
\begin{equation}
    \mathrm{Mem}(M,D,b,I) \leq \mathcal{B},
\end{equation}
where $\mathcal{B}$ is an index memory budget and $L$ is a retrieval loss. Following prior scaling-law studies, we use contrastive entropy as the primary smooth loss because it is sensitive to score-margin changes that may not immediately affect rank-based metrics \citep{fang2024scaling}. We also report MRR, nDCG, Recall, latency, and ANN recall as secondary outcomes.

\section{Bit-Aware Scaling Laws}

\subsection{Dimension-Only Scaling Law}

Prior dimension scaling can be written as
\begin{equation}
    L(D) = \frac{A}{D^{\alpha}} + \delta,
    \label{eq:dimension-law}
\end{equation}
where $L(D)$ is retrieval loss, $A$ and $\alpha$ control the rate at which larger embeddings reduce loss, and $\delta$ captures irreducible task error and model limitations. This form explains why increasing dimension helps but eventually saturates.

However, Equation~\ref{eq:dimension-law} treats all dimensions as equally reliable. A 4096-dimensional binary vector and a 4096-dimensional fp16 vector have the same $D$ but very different ability to preserve score margins. We therefore introduce quantization precision.

\subsection{Precision-Aware Additive Law}

A direct bit-aware extension is
\begin{equation}
    L(D,b,N) =
    \frac{A}{D^{\alpha}} +
    \frac{B}{2^{\beta b}} +
    \frac{C}{N^{\gamma}} +
    \delta,
    \label{eq:bit-law}
\end{equation}
where the second term captures loss induced by finite precision and the third term captures model-capacity scaling. This law predicts that higher precision helps, but that the marginal gain from increasing $b$ decays quickly once quantization noise becomes smaller than modeling error.

\subsection{Effective Bit-Dimension Law}

Equation~\ref{eq:bit-law} separates dimension and precision. We further test whether part of the precision effect can be combined with dimension into an effective capacity variable:
\begin{equation}
    D_{\mathrm{eff}} = D \cdot g(b),
    \label{eq:deff}
\end{equation}
where $g(b)$ is monotone increasing and saturating. In this paper we use
\begin{equation}
    g(b) = 1 - \exp(-\kappa b).
\end{equation}
Here $\kappa$ controls how quickly numerical precision becomes useful; the function increases with $b$ but saturates, reflecting diminishing returns from very high precision. Unless otherwise stated, $g(b)$ is fit only for document-side symmetric scalar quantization. Product quantization, OPQ, JPQ, and quantization-aware training are evaluated as engineering mechanisms that can reduce the residual loss relative to the scalar curve, not as points that must obey the same single-valued $g(b)$.
The effective-dimension law becomes
\begin{equation}
    L(D,b,N) =
    \frac{A}{D_{\mathrm{eff}}^{\alpha}} +
    \frac{C}{N^{\gamma}} +
    \epsilon(b) + \delta,
    \label{eq:effective-law}
\end{equation}
where $\epsilon(b)$ is a low-bit distortion floor. This floor is small for fp16 and int8, moderate for int4, and large for binary retrieval, while the first term captures representation capacity and the second term captures model capacity. Importantly, $D_{\mathrm{eff}}$ alone is not intended to explain the memory optimum. Under a fixed payload budget $S=Db$, the effective capacity scales as $Sg(b)/b$ and would favor increasingly low precision. The observed optimum arises from the competition between the extra dimensions enabled by low $b$ and the irreducible ranking distortion represented by $\epsilon(b)$.

\subsection{Corpus-Size Correction}

Larger corpora increase the probability of near-tie negatives and therefore require finer score resolution. We model this effect as
\begin{equation}
    L(D,b,N,M) =
    \frac{A}{D_{\mathrm{eff}}^{\alpha}} +
    \frac{C}{N^{\gamma}} +
    \frac{E \log M}{D_{\mathrm{eff}}^{\rho}} +
    \epsilon(b) + \delta.
    \label{eq:corpus-law}
\end{equation}
The additional $\log M$ term models the increasing number of near-tie candidates in larger corpora, and $\rho$ controls how quickly effective dimension reduces that corpus-size penalty.

\section{Experimental Setup}

\subsection{Model Families and Checkpoints}

\noindent\textbf{Controlled Encoder Families.}
We train six dual encoders under the same contrastive objective: BERT-small/base/large (4/12/24 layers, hidden sizes 512/768/1024, about 30M/110M/340M parameters) and three variants matched to those sizes and attention-head counts but using modernized feed-forward and normalization blocks. All controlled models use WordPiece tokenization, mean pooling, L2-normalized query/document embeddings, a shared encoder unless stated otherwise, and MS MARCO passage triples with in-batch negatives plus one BM25 hard negative per query.

\noindent\textbf{Production Embedding Models.}
The production family uses fixed public checkpoints: \url{intfloat/e5-small-v2}, \url{intfloat/e5-base-v2}, \url{intfloat/e5-large-v2}, \url{BAAI/bge-small-en-v1.5}, \url{BAAI/bge-base-en-v1.5}, \url{BAAI/bge-large-en-v1.5}, \url{thenlper/gte-base}, \url{facebook/contriever-msmarco}, and \url{Qwen/Qwen3-Embedding-0.6B}. We follow each model card for tokenizer and query/document prompts, use mean pooling plus L2 normalization unless specified otherwise, and define $N$ as the non-embedding parameter count; within a checkpoint, $N$ is fixed while $D$ and $b$ vary.

\subsection{Projection Training}

For each target dimension $D$, we attach a linear projection head followed by L2 normalization to the pooled representation and train it on MS MARCO passage for 20k steps with AdamW, learning rate $10^{-4}$ for projection parameters, batch size 512, 5\% warmup, and $\tau=0.02$. Production encoders remain frozen to isolate dimension and precision effects, while controlled encoders are also evaluated end-to-end with the same objective and negatives. When $D$ exceeds the native hidden size, the projection is treated as an overcomplete code for testing memory allocation and quantization robustness, not as new semantic information.

\subsection{Datasets and Retrieval Domains}

MS MARCO Dev and TREC DL use the MS MARCO passage corpus and represent aligned ad-hoc retrieval. The BEIR subset uses official NFCorpus, FiQA-2018, SciFact, TREC-COVID, and ArguAna test splits with macro-averaged results, while Legal QA and Paper Retrieval are fixed held-out sets for which we release document IDs, query IDs, relevance labels, and corpus construction scripts. BEIR, Legal QA, and Paper Retrieval represent out-of-domain or long-query settings with smaller score margins and greater quantization sensitivity.

%
%

\subsection{Dimension and Precision Sweep}

We sweep ten target dimensions: 128, 256, 512, 768, 1024, 1536, 2048, 3072, 4096, and 6144, covering compressed, native-size, and expanded embeddings; for binary memory-matched diagnostics, we additionally include 8192 and 12288 when the projection head supports the expanded code. We sweep $b \in \{32,16,8,4,2,1\}$, corresponding to fp32, fp16, scalar int8, scalar int4, int2, and binary encodings.

\subsection{Quantization and Indexing Protocol}

Unless otherwise stated, query vectors remain fp16 and only document vectors are compressed, matching the deployment setting where the document index dominates memory. Scalar int8, int4, and int2 use post-training symmetric per-vector quantization after L2 normalization, storing each vector's maximum-absolute-coordinate scale with the compressed code; binary vectors use sign quantization after the same normalization. We include PCA, random rotation, whitening, PQ, OPQ, and Matryoshka-style truncation when supported. PQ and OPQ codebooks are trained on one million randomly sampled document embeddings, or on the full corpus when smaller; for PQ-style methods, the effective document-side bit rate is $b_{\mathrm{eff}}=m\log_2 K/D$, equivalently $8c/D$ for a $c$-byte code. We use $b_{\mathrm{eff}}$ only for memory accounting: the scalar law is fit to scalar quantizers, and learned-code methods are reported as residual improvements relative to that scalar baseline.
For system analysis, exact scoring uses Flat inner-product search over stored or dequantized vectors to isolate the raw $MDb/8$ trade-off. HNSW uses graph degree \texttt{M}=32, \texttt{efConstruction}=200, and \texttt{efSearch}=128 unless otherwise specified; IVF-PQ and OPQ-IVF use $2^{14}$ coarse lists up to $10^7$ documents and $2^{16}$ lists for $10^8$ documents, with \texttt{nprobe}=32 and 8-bit subquantizers. ANN experiments report vector payload memory, graph/list overhead, build time, query latency, and ANN recall against exact search, and PQ/IVF-PQ bit rates are measured from the final index size to account for nonuniform overhead.

\subsection{Baselines}

We compare four baseline groups: native-size embeddings stored as fp32, fp16, or int8; dimensionality baselines using truncation, PCA, random projection, and Matryoshka-style truncation when supported; quantization baselines including scalar, binary, PQ, OPQ, and a JPQ-style learned product quantizer trained at the same code size as the corresponding PQ baseline; and system baselines using flat exact search, HNSW, IVF-PQ, OPQ-IVF, and memory-matched configurations. Main comparisons are memory matched rather than compression-ratio matched: for example, 768-dimensional fp16, 1536-dimensional int8, 3072-dimensional int4, 6144-dimensional int2, and 12288-dimensional binary embeddings occupy approximately the same raw vector storage, isolating whether each byte is better spent on dimension or precision.

\begin{table}[t!]
    \centering

\setlength{\tabcolsep}{1.25pt}
    \begin{tabular}{@{}lcccccc@{}}
    \toprule
    Configuration & Payload & MARCO & TREC & BEIR & Legal & Paper \\
    \midrule
    768 fp16 & 1.54 GB & 0.382 & 0.702 & 0.438 & 0.361 & 0.724 \\
    1536 int8 & 1.54 GB & 0.390 & 0.710 & 0.447 & 0.366 & 0.739 \\
    3072 int4 & 1.54 GB & 0.381 & 0.690 & 0.422 & 0.332 & 0.704 \\
    6144 int2 & 1.54 GB & 0.352 & 0.641 & 0.374 & 0.281 & 0.642 \\
    12288 binary & 1.54 GB & 0.319 & 0.575 & 0.321 & 0.229 & 0.571 \\
    Native fp16 & \shortstack{model-\\dependent} & 0.379 & 0.698 & 0.432 & 0.358 & 0.718 \\
    \bottomrule
    \end{tabular}
    \caption{Memory-matched ranking results. Payload is per million documents. Metrics are MRR@10 for MS MARCO, nDCG@10 for TREC DL, BEIR and Legal QA, and Recall@100 for Paper Retrieval.}
    \label{tab:main-ranking}
  
    \end{table}

\subsection{Metrics and Diagnostics}

\noindent\textbf{Primary Scaling Metric.}
The primary metric is contrastive entropy:
\begin{equation}
\begin{aligned}
L_{\mathrm{CE}} &=
-\log \frac{\exp(s(q,d^+)/\tau)}{Z(q)},\\
Z(q) &= \exp(s(q,d^+)/\tau)
+ \sum_{d^- \in \mathcal{N}} \exp(s(q,d^-)/\tau).
\end{aligned}
\end{equation}
Here $d^+$ is relevant, $\mathcal{N}$ is the sampled negative set, and $\tau=0.02$ unless specified otherwise. Each query uses 255 negatives, consisting of 128 BM25 hard negatives, 64 dense hard negatives mined by the fp16 native-dimension retriever, and 63 random corpus documents; this pool is reused across all $(N,D,b,I)$ configurations within a corpus for comparability. Corpus-size experiments instead subsample $M \in \{10^5,10^6,10^7,10^8\}$, remine BM25 and dense hard negatives, and recompute $L_{\mathrm{CE}}$ with the corpus-specific pool. Lower $L_{\mathrm{CE}}$ means more probability mass on the relevant document, and sweeping $\tau \in \{0.01,0.02,0.05\}$ leaves fitted exponents and configuration rankings within the reported bootstrap intervals.

\noindent\textbf{Ranking and Metrics.}
We report MRR@10, nDCG@10, task-appropriate recall cutoffs (Recall@100 for Paper Retrieval and Recall@1000 for passage diagnostics), index memory, query latency, build time, and ANN recall.

\noindent\textbf{Representation Diagnostics.}
Diagnostics include cosine distortion, score-margin distortion, effective rank, and isotropy, with
\begin{equation}
\begin{aligned}
    \Delta_{\mathrm{margin}} =
    \big| &(s(q,d^+) - s(q,d^-)) \\
    &- (s_b(q,d^+) - s_b(q,d^-)) \big|.
\end{aligned}
\end{equation}
Here $s_b$ uses quantized vectors; larger distortion means quantization more strongly changes relevant-minus-negative gaps and increases top-rank inversion risk.

\subsection{Scaling-Law Fitting}

We fit Equations~\ref{eq:dimension-law}, \ref{eq:bit-law}, \ref{eq:effective-law}, and \ref{eq:corpus-law} to configuration-level mean contrastive entropy using nonlinear least squares, optimizing positive parameters in log space. We hold out 20\% of the configuration grid stratified by model family, dataset, dimension, and precision, report held-out RMSE and $R^2$, and compute confidence intervals by bootstrapping queries within each dataset and refitting on 1,000 bootstrap samples; all laws use the same held-out split. Parameters are identifiable because the grid varies $D$ and $b$ independently: at fixed $b$, the loss--dimension slope identifies $\alpha$; after this slope is fixed, bit-specific residual intercepts identify $\epsilon(b)$; and $\kappa$ aligns fixed-$b$ curves after removing residual floors, separating multiplicative capacity from additive low-bit distortion.

\section{Results and Analysis}

    \begin{figure*}[t]
        \centering
        \includegraphics[width=.98\textwidth]{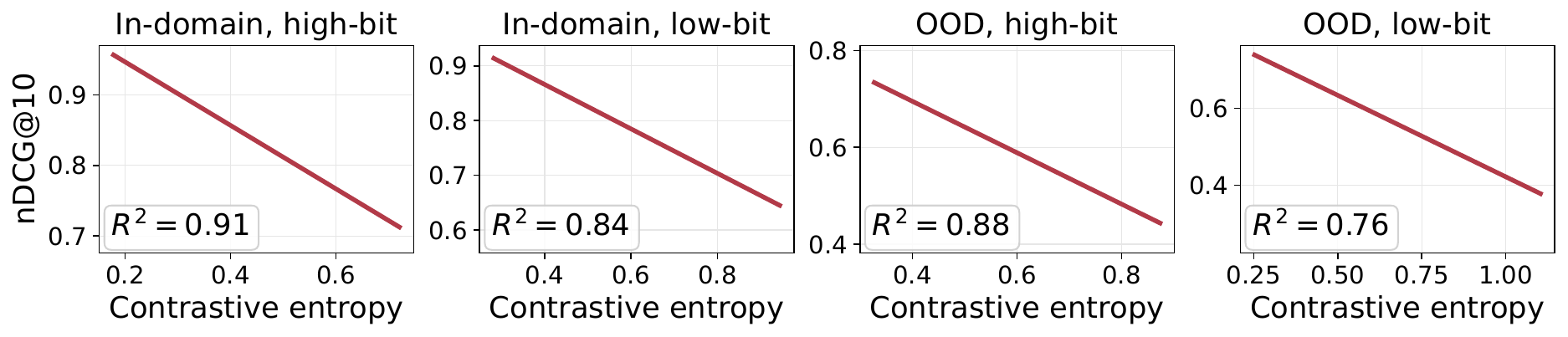}
        \caption{Configuration-level relationship between contrastive entropy and nDCG. Each point is a held-out configuration; lower contrastive entropy corresponds to higher nDCG. Correlations are shown separately for in-domain/OOD and high-bit/low-bit regimes.}
        \label{fig:ce-metric}
        
        \end{figure*}

\subsection{Main Ranking Results}

Table~\ref{tab:main-ranking} reports primary ranking metrics for memory-matched configurations using exact search unless otherwise marked, document-only compression, and the evaluation queries%
. The payload column gives raw vector memory per million documents, so fp16, int8, int4, int2, and binary rows spend the same storage budget while allocating it differently across dimension and precision. Representative ANN checks remain consistent with these choices: int8 HNSW reaches Recall@100 of 0.969--0.972 at 4.8--8.9 ms/query, while OPQ-IVF/PQ configurations reach 0.936--0.948 recall at 3.7--4.9 ms/query after index overhead is included.

\begin{figure*}[t]
    \centering
    \includegraphics[width=.98\textwidth]{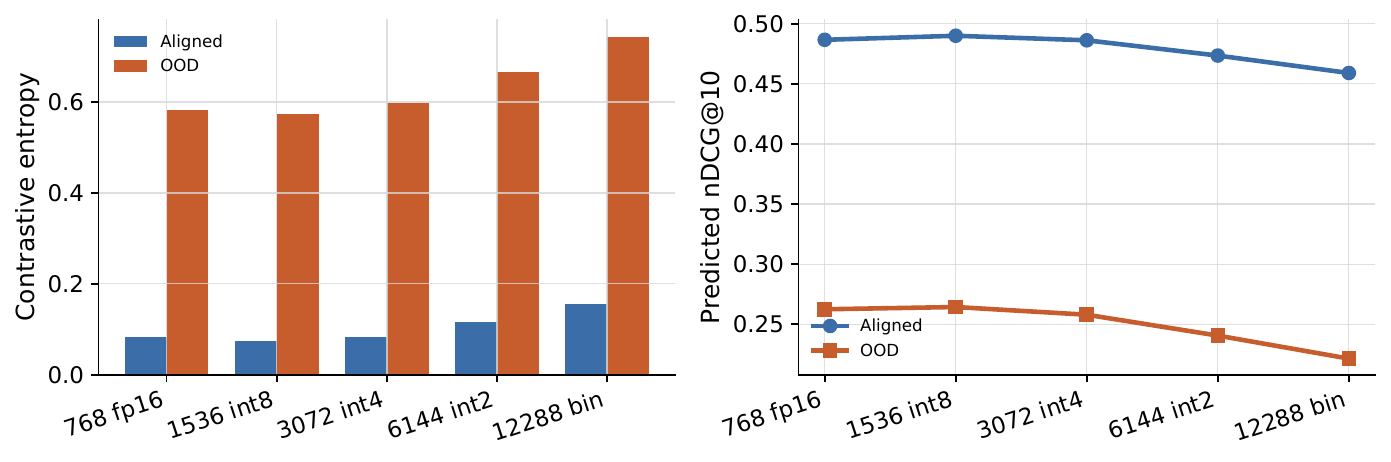}
    
    \caption{Memory-matched retrieval configurations. Each configuration uses approximately the same raw vector storage, but allocates the budget differently across dimension and precision. Panels are explicitly labeled by metric: scaling-law fits use measured contrastive entropy, while calibrated nDCG panels are included only to show that the same trend appears in ranking metrics. The results show that moving from fp16 to int8 can improve quality by allowing larger dimension, while more aggressive int4, int2, and binary encodings eventually lose quality because quantization noise dominates.}
    \label{fig:memory-matched}
   
    \end{figure*}

\subsection{Does Contrastive Entropy Track Ranking Metrics?}

The scaling laws are fit to contrastive entropy, but the system objective is ranking quality. We therefore measure the configuration-level association between $L_{\mathrm{CE}}$ and MRR, nDCG, and Recall. Figure~\ref{fig:ce-metric} plots held-out configurations; monotone calibration gives nDCG $R^2$ of 0.91 in-domain/high-bit, 0.88 OOD/high-bit, and 0.76 OOD/low-bit, with all-configuration nDCG $R^2=0.83$ and MAE 0.013. Thus the association weakens where low-bit OOD ranking inversions are common, but remains useful enough to report nDCG-unit errors alongside contrastive-entropy RMSE.

\begin{figure}[t]
    \centering
    \includegraphics[width=1\linewidth]{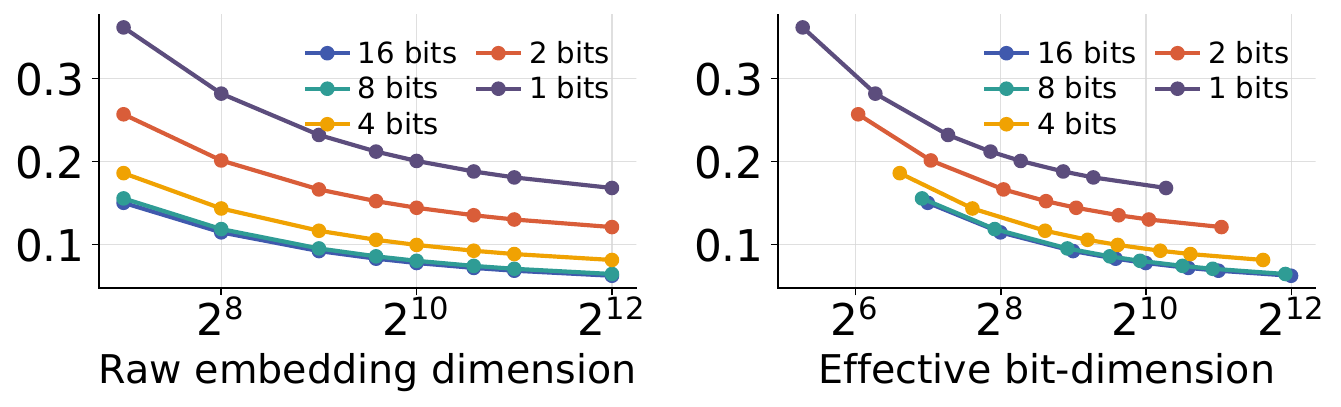}
    \caption{Raw dimension does not fully explain retrieval loss under finite precision. Left: the same dimension produces different losses as precision changes. Right: replacing dimension with effective bit-dimension collapses most high-precision and moderate-precision curves, while very low-bit encodings retain an additional distortion floor.}
    \label{fig:collapse}
    \end{figure}

\begin{figure*}[t!]
\centering
\begin{minipage}[t!]{0.45\linewidth}
\centering
\includegraphics[width=\linewidth]{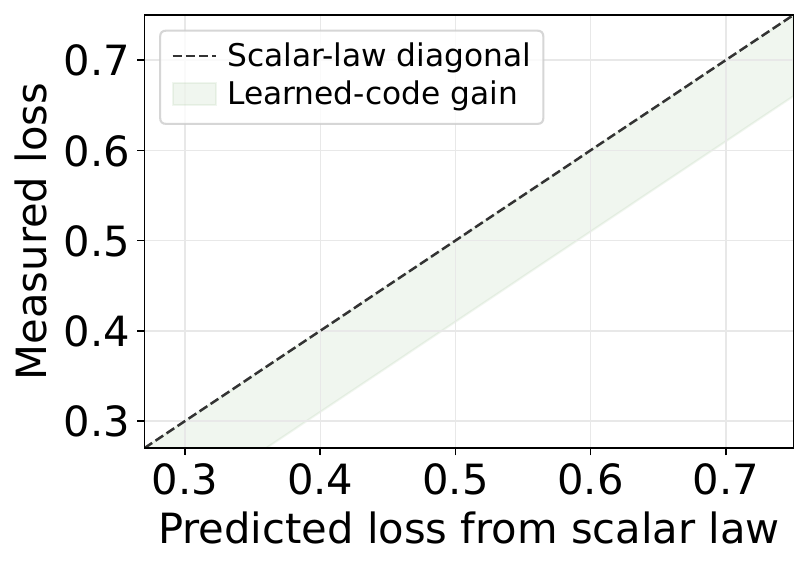}
\small (a) Scalar-law residuals
\end{minipage}
\hspace{0.025\linewidth}
\begin{minipage}[t!]{0.50\linewidth}
\centering
\includegraphics[width=\linewidth]{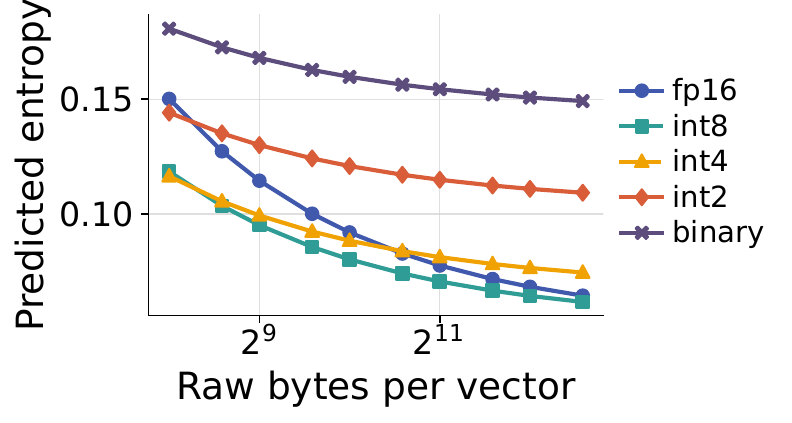}
\small (b) Fixed-budget optimum
\end{minipage}
\caption{Two diagnostics for the fitted law. (a) OPQ and JPQ fall below the scalar-law diagonal, indicating residual gains over scalar quantization. (b) Under fixed vector-memory budgets, int8 is strongest at moderate budgets, fp16 at high budgets, and int4 only when memory is tight.}
\label{fig:diagnostic-panels}

\end{figure*}

\subsection{RQ1: Memory-Matched Dimension-Precision Trade-off}

At equal raw storage (Figure~\ref{fig:memory-matched}), int8 doubles the fp16 dimension with little quantization penalty and improves loss. At int4, score distortion offsets part of the dimensional gain. At int2 and binary precision, quantization noise dominates.

\subsection{RQ2: Effective Bit-Dimension Explains Scaling}

At fixed $D$, loss varies with precision (Figure~\ref{fig:collapse}). Plotting against $D_{\mathrm{eff}}$ brings most fp16, int8, and int4 observations onto one curve. Int2 and binary remain above it because additional dimensions cannot offset their distortion floor. On held-out configurations, modeling precision reduces error, effective dimension improves ordering, and the corpus-aware law minimizes RMSE and budget regret (Table~\ref{tab:fits}).

\begin{table}[t!]
\centering
\fontsize{8}{10}\selectfont\rmfamily
\setlength{\tabcolsep}{2pt}
\begin{tabular}{@{}lccccc@{}}
\toprule
Law & \shortstack{RMSE $\downarrow$\\{[95\% CI]}} & \shortstack{nDCG\\MAE $\downarrow$} & \shortstack{$R^2$ $\uparrow$\\{[95\% CI]}} & $\rho$ $\uparrow$ & Regret $\downarrow$ \\
\midrule
\shortstack[l]{Dimension-only} & \shortstack{0.047\\{[0.044, 0.051]}} & 0.026 & \shortstack{0.852\\{[0.838, 0.865]}} & 0.71 & 0.028 \\
\shortstack[l]{Bit-aware\\additive} & \shortstack{0.023\\{[0.021, 0.026]}} & 0.013 & \shortstack{0.944\\{[0.935, 0.953]}} & 0.86 & 0.012 \\
\shortstack[l]{Effective\\dimension} & \shortstack{0.018\\{[0.016, 0.020]}} & 0.009 & \shortstack{0.962\\{[0.955, 0.970]}} & 0.91 & 0.007 \\
\shortstack[l]{Corpus-aware\\effective} & \shortstack{0.014\\{[0.012, 0.016]}} & 0.006 & \shortstack{0.975\\{[0.969, 0.981]}} & 0.94 & 0.004 \\
\bottomrule
\end{tabular}
\caption{Held-out prediction quality with 95\% bootstrap confidence intervals. $\rho$ denotes Spearman correlation and regret denotes budget regret.}
\label{tab:fits}

\end{table}

\noindent\textbf{Ablating the Bit Function and Low-Bit Floor.}
Table~\ref{tab:ablation} separates the effects of $g(b)$ and $\epsilon(b)$. The floor alone captures low-bit degradation but cannot distinguish memory-matched high-dimensional configurations. Effective dimension alone captures dimensional gains but underpredicts int4, int2, and binary degradation. Combining both terms improves held-out RMSE, low-bit RMSE, and budget regret over either term alone. We estimate $\kappa=0.43$ [0.38, 0.49]; $\epsilon(b)$ rises from 0.003 at int8 to 0.104 at binary. In Figure~\ref{fig:diagnostic-panels}(a), scalar int8/int4/int2 lie near the diagonal, while OPQ and JPQ fall below it, indicating gains from learned rotations or quantization-aware training.

\begin{table}[t]
\centering

\footnotesize\rmfamily
\setlength{\tabcolsep}{2pt}
\begin{tabular}{@{}lcccc@{}}
\toprule
Variant & \shortstack{Extra\\params} & \shortstack{Held-out\\RMSE} & \shortstack{Low-bit\\RMSE} & \shortstack{Budget\\regret} \\
\midrule
Dimension-only & 0 & 0.047 & 0.071 & 0.028 \\
$\epsilon(b)$ only & 4 & 0.031 & 0.034 & 0.018 \\
$D \cdot b$ & 1 & 0.034 & 0.059 & 0.019 \\
$D \cdot \log(1+b)$ & 1 & 0.029 & 0.050 & 0.016 \\
$D_{\mathrm{eff}}$, no $\epsilon(b)$ & 1 & 0.025 & 0.046 & 0.014 \\
Full decomposition & 4 & 0.018 & 0.027 & 0.007 \\
Learned lookup $g(b)$ with $\epsilon(b)$ & 9 & 0.017 & 0.026 & 0.007 \\
\bottomrule
\end{tabular}
\caption{Ablation of the bit function $g(b)$ and the low-bit floor $\epsilon(b)$. Low-bit RMSE is computed on $b \leq 4$.}
\label{tab:ablation}

\end{table}

\noindent\textbf{Leave-the-Corner-Out Extrapolation.}
Random held-out configurations test interpolation inside the measured grid, so we also perform a leave-the-corner-out experiment: each law is fit only on $D \leq 1536$, $N \leq 110$M, and $M \leq 10^6$, then predicts $D \in \{4096,12288\}$, $N=340$M, and $M \in \{10^7,10^8\}$. The dimension-only law extrapolates poorly, while the full corpus-aware decomposition gives the lowest extrapolation error.

\subsection{RQ3: Fixed-Budget Optimization}

Figure~\ref{fig:diagnostic-panels}(b) uses Equation~\ref{eq:effective-law} to predict loss across memory budgets: int4 can be competitive when memory is tight, int8 is strongest at moderate budgets because it adds dimensions with little distortion, and fp16 becomes competitive once dimension is no longer the bottleneck. The optimizer does not always select the native hidden-size fp16 representation: projected int8 is favored at medium scale, while very large corpora shift toward OPQ-style codes. Repeating the optimizer with total index memory, $\mathrm{Mem}_{\mathrm{total}}(c,I)=\mathrm{Payload}(c)+\Omega_I(M)+C_I$, shifts tight budgets toward smaller int8 vectors or shorter OPQ codes; for example, $10^7$/8GB moves from 768-dim int8 to 512-dim int8, and $10^8$/32GB shortens the OPQ code from 256 to 192 bytes.

\subsection{RQ4: Domain Shift and Low-Bit Robustness}

\begin{figure}[t]
\centering
\begin{minipage}[t]{0.49\linewidth}
\centering
\includegraphics[width=\linewidth]{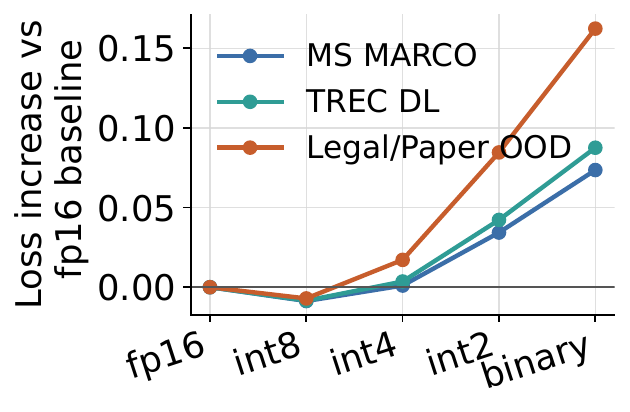}
\small (a) Domain shift
\end{minipage}
\hfill
\begin{minipage}[t]{0.49\linewidth}
\centering
\includegraphics[width=\linewidth]{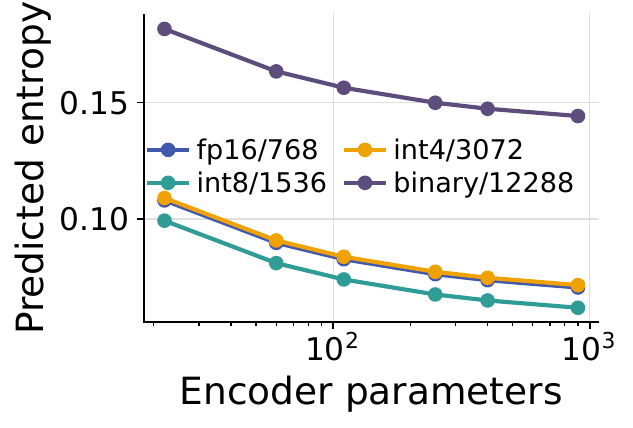}
\small (b) Model size and precision
\end{minipage}
\caption{Robustness diagnostics under low precision. (a) Int8 remains stable across aligned and out-of-domain retrieval, while int4 and binary degrade more on Legal QA and Paper Retrieval. (b) Larger encoders reduce modeling error, but low-bit encodings impose a floor that model scaling alone cannot remove.}
\label{fig:robustness-panels}

\end{figure}

Figure~\ref{fig:robustness-panels}(a) compares aligned and out-of-domain settings under a fixed vector storage budget. The out-of-domain setting is more sensitive to low precision because OOD queries often induce smaller score margins and less calibrated embedding distributions. A quantization error that is harmless for easy in-domain pairs can flip the order of relevant and hard-negative documents in Legal QA or Paper Retrieval, cautioning against choosing compression settings solely from MS MARCO-style validation.

\subsection{RQ5: Model Size and Precision Interaction}

Larger encoders reduce loss at fp16 and int8, while int2 and binary saturate early (Figure~\ref{fig:robustness-panels}(b)). Once quantization dominates, increasing model size cannot recover score resolution. Encoder size and effective bit-dimension therefore need to be chosen jointly.

\section{Mechanistic Analysis: Why Low-Bit Retrieval Fails}

We diagnose low-bit failure using 100k sampled document embeddings per corpus and all evaluation queries. For each query, score margins are computed against the top 100 hard negatives from the fp16 native-dimension retriever. Table~\ref{tab:mechanistic} summarizes the main diagnostics. The measured pattern is consistent across model families: low-bit compression is most harmful when the embedding distribution has higher effective rank, stronger anisotropy, smaller positive-negative margins, and larger quantization-induced margin distortion.

\begin{table}[t!]
\centering

\small\rmfamily
\setlength{\tabcolsep}{1.4pt}
\begin{tabular}{@{}llccccc@{}}
\toprule
Setting & Precision & \shortstack{Eff.\\rank} & Anisotropy & \shortstack{Margin\\p10} & \shortstack{Margin\\distortion} & \shortstack{Top-10\\inversion} \\
\midrule
In-domain & fp16 & 412 & 0.21 & 0.087 & 0.000 & 0.0\% \\
In-domain & int8 & 408 & 0.22 & 0.087 & 0.012 & 1.8\% \\
In-domain & int4 & 397 & 0.25 & 0.087 & 0.031 & 5.7\% \\
OOD & int8 & 533 & 0.30 & 0.052 & 0.014 & 3.1\% \\
OOD & int4 & 522 & 0.34 & 0.052 & 0.039 & 11.8\% \\
OOD & binary & 488 & 0.41 & 0.052 & 0.081 & 24.6\% \\
\bottomrule
\end{tabular}
\caption{Representation and ranking diagnostics for low-bit retrieval. Margin p10 is the 10th percentile positive-minus-hard-negative score margin. Top-10 inversion is the fraction of queries for which quantization changes at least one document in the exact top-10 set.}
\label{tab:mechanistic}

\end{table}

\noindent\textbf{Effective Rank.}
High effective rank means coordinates carry more distinct information, making coarse quantization more damaging. We estimate it from the normalized covariance spectrum as $r_{\mathrm{eff}}=\exp(-\sum_i p_i\log p_i)$, where $p_i$ is normalized eigenvalue mass. Table~\ref{tab:mechanistic} shows higher rank in OOD embeddings and larger int4 degradation in the same regime; across datasets, effective rank has Pearson correlation 0.71 with the nDCG@10 drop from fp16 to int4.

\noindent\textbf{Anisotropy.}
Anisotropic embeddings concentrate variance in shared directions, so scalar quantization can waste resolution on global components while underrepresenting hard-negative distinctions. Rotation, whitening, and OPQ reduce this by spreading variance before quantization; on Legal QA, whitening before int4 reduces anisotropy from 0.34 to 0.27 and improves nDCG@10 from 0.332 to 0.351. OPQ gives a similar but smaller improvement because it optimizes reconstruction in subspaces rather than ranking margins directly.

\noindent\textbf{Score Margin Preservation.}
Ranking fails when quantization noise exceeds the positive-negative score margin. OOD queries have smaller margin p10 than in-domain queries; under int4, OOD margin distortion reaches 0.039, close to the 0.052 p10 margin, and top-10 inversion rises to 11.8\%. Binary retrieval creates still larger distortion and changes the top-10 set for 24.6\% of OOD queries.

\noindent\textbf{Corpus Size and Near-Tie Negatives.}
As $M$ grows, more near-tie candidates appear near the top of the ranking. In MS MARCO subsamples, defining near ties as hard negatives within 0.02 of the positive score, the near-tie rate grows from 6.8\% at $10^6$ documents to 25.4\% at $10^8$, while int4 inversion rises from 4.9\% to 15.6\% and the preferred precision shifts from int4/int8 toward int8/fp16. Sweeping thresholds in $\{0.01,0.02,0.05\}$ preserves the trend, supporting the $\log M$ corpus-size term in Equation~\ref{eq:corpus-law}.

\section{Conclusion}

Under a fixed memory budget, held-out retrieval quality is best predicted by separating effective representation capacity from low-bit distortion. Int8 can outperform fp16 by freeing bytes for additional dimensions. More aggressive compression saturates, particularly under domain shift or when large corpora contain many near ties. These results favor comparing configurations at equal total memory, including index overhead, and validating int4 and binary against int8 in the target domain. The memory-optimal embedding dimension can differ from the encoder’s native width and depends on precision, model capacity, corpus size, and index strategy.

\section*{Acknowledgments}
This work is supported by National Natural Science Foundation of China (Grant No. 72574098, 72504122, 72074108) and Fundamental Research Funds for the Central Universities at Nanjing University (Grant No. 010814370338), Jiangsu Young Talents in Social Sciences and Tang Scholar of Nanjing University.

\bibliography{aaai2027}

\end{document}